\documentclass[10pt,letterpaper]{article}
\usepackage[margin=1in]{geometry}

\usepackage{amsmath,amssymb}

\usepackage{changepage}

\usepackage{textcomp,marvosym}

\usepackage{cite}

\usepackage{nameref,hyperref}
\hypersetup{colorlinks=true,linkcolor=blue,citecolor=blue,urlcolor=blue}

\usepackage{lmodern}
\usepackage[nopatch=eqnum]{microtype}
\DisableLigatures[f]{encoding = *, family = * }

\usepackage[table]{xcolor}

\usepackage{array}
\newcolumntype{+}{!{\vrule width 2pt}}

\newlength\savedwidth

\usepackage[aboveskip=1pt,labelfont=bf,labelsep=period,justification=raggedright,singlelinecheck=off]{caption}

\makeatletter
\renewcommand{\@biblabel}[1]{\quad#1.}
\makeatother

\usepackage{lastpage,fancyhdr,graphicx}
\usepackage{amsthm}
\newtheorem{theorem}{Theorem}[section]

\begin{document}
\vspace*{0.2in}

\begin{flushleft}
{\Large
\textbf\newline{
A Network-Based Analysis of Rotating Savings and Credit Associations 
} 
}
\newline
\\
Vicente Vargas-Panesso\textsuperscript{1},
Nicanor Quijano\textsuperscript{1},
Monica Tatiana Perdomo\textsuperscript{2},
Jesús María Godoy\textsuperscript{3}, and
Luis Felipe Giraldo\textsuperscript{4*}
\\
\bigskip
\textbf{1} Department of Electrical and Electronic Engineering, Universidad de los Andes, Bogotá, Colombia
\\
\textbf{2} Department of Psychology, Universidad de Ibague, Ibague, Colombia
\\
\textbf{3} International Bussiness Administration, Universidad de Ibague, Ibague, Colombia 
\\
\textbf{4} Department of Biomedical Engineering, Universidad de los Andes, Bogotá, Colombia
\\
\bigskip

%
%





* lf.giraldo404@uniandes.edu.co

\end{flushleft}
\section*{Abstract}

Rotating Savings and Credit Associations (ROSCAs) are informal financial cooperation mechanisms that have emerged worldwide, enabling low-income communities to save, access credit, and overcome financial challenges. Mathematical and computational models are essential for understanding their dynamics, yet most existing work has examined single ROSCAs within homogeneous populations, overlooking the complex reality in which multiple, diverse associations coexist and influence one another in heterogeneous communities with varied financial goals. This paper addresses this gap by modeling a community as a network of agents and associations, where the potential benefits of ROSCA membership are captured through payoff functions embedded in the network structure. Our framework describes how individuals choose among different ROSCAs and how communities self-organize across available associations. Using this network-based approach, we assess the potential effects of various regulatory interventions on these cooperation mechanisms. Our results indicate that restrictions on association size may disproportionately disadvantage the most vulnerable members, and that the order in which membership opportunities arise significantly shapes community-wide outcomes. We complement our theoretical analysis with empirical survey data from Colombia. The model shows how widespread ROSCA adoption can emerge from the self-interested actions of individuals pursuing personal financial objectives. Based on these insights, we offer policy recommendations to strengthen the role and effectiveness of these informal financial institutions.

\section*{Author summary}

People worldwide seek to improve their financial security through saving, investing, and insurance. However, individuals in low-income communities often cannot access traditional banking services due to high fees and barriers. To address this challenge, community-based financial cooperation mechanisms have emerged globally, with Rotating Savings and Credit Associations being among the most prevalent. In these associations, members regularly contribute money to a common pool that rotates among participants, helping them save, invest in durable goods, or handle emergencies.
We developed a network-based computational model to understand how these financial associations function within communities and affect different types of participants, those seeking to save, invest, or manage financial vulnerabilities. Our approach goes beyond previous studies by examining how multiple associations coexist and influence each other, while accounting for the dynamic nature of membership changes over time. Our findings reveal that policies limiting association membership can inadvertently harm the most vulnerable community members. We identify several policy interventions that could better support vulnerable populations while maintaining the effectiveness of these cooperative mechanisms. This research helps explain why these community-based financial systems remain prevalent worldwide and provides insights for designing policies that enhance community financial well-being without disrupting successful grassroots solutions.


%
\section{Introduction}
\label{sec:intro}
%

Individuals are constantly striving to improve their financial well-being through saving, investing, and purchasing insurance to cover potential eventualities. However, those in low-income communities often lack access to traditional financial services \cite{poorEconomics}. For example, fees associated with savings accounts can be prohibitive. As a result, various mechanisms of financial cooperation have proliferated globally, enabling community members to support one another and achieve goals that would otherwise be unattainable. One such mechanism is the Rotating Savings and Credit Associations (ROSCAs). In ROSCAs, members periodically contribute a fixed amount of money to a common fund (a fee), which is then given to one member in each meeting on a rotating basis until all members have received the pot. ROSCAs are commonly used for saving money \cite{38_zambrano}, investing in durable products \cite{1_zambrano}, and covering emergencies \cite{6_zambrano,8_zambrano, 41_zambrano}. Their versatility and global presence, especially in Africa, Asia, and Latin America, have generated interest in studying their methodologies and effects.

\begin{figure}[h]
    \centering
    \includegraphics[width = 0.95 \textwidth]{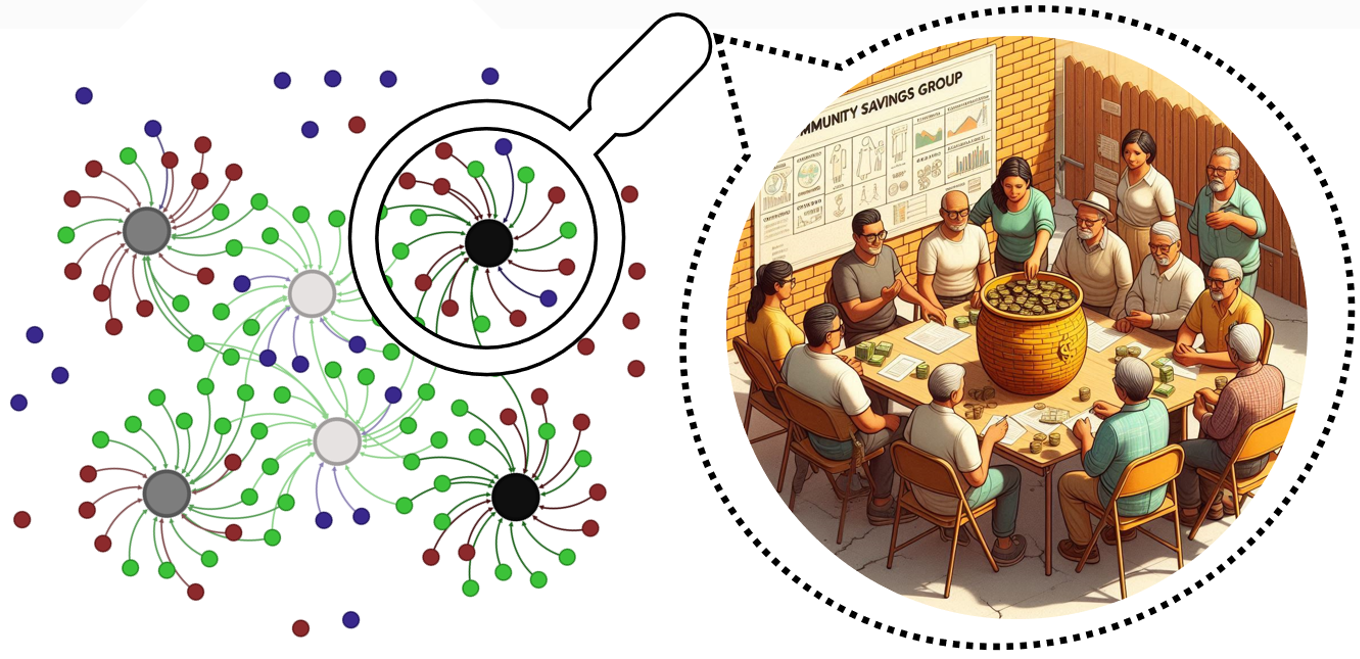}
    \caption{Representation of how a network would capture the distribution of 120 people across 6 existing associations. The vulnerable are represented in red, the investors in blue, and the savers in green. The ROSCAs are the larger nodes, random in white, fixed in gray, and bidding in black.}
    \label{fig:image_roscas}
\end{figure}

Mathematical and computational models are useful for analyzing these financial cooperation mechanisms. These models provide a deeper understanding of the behaviors and expectations of communities using ROSCAs and allow for the design and testing of policies aimed at improving community welfare without the constraints of field studies. For a comprehensive review of ROSCA literature, refer to \cite{Review_Zambrano}.

Some pioneering works in this field introduced mathematical models to understand ROSCAs, demonstrating their efficiency for purchasing indivisible durable goods \cite{TheEconomicsOfRotatingSavings,RotatingSavingsandCreditAssociationsCreditMarket}. However, these studies have limitations: they consider only two types of ROSCAs, bidding and random, ignoring the fixed type extensively reported in the literature \cite{Review_Zambrano}. They also overlook ROSCAs' effectiveness in risk management and contingencies \cite{6_zambrano,8_zambrano,41_zambrano}. Furthermore, by comparing ROSCAs to other credit mechanisms and concluding inefficiency, they fail to explain the practical prevalence of ROSCAs. Recent works have proposed modifications to ROSCAs to improve efficiency and address empirical issues \cite{zambrano2022variations, villasanti2018feedback}. Other studies have explored optimal allocation of ROSCA turns \cite{abebe2022algorithmic}. However, these often assume a fixed set of members, ignoring the dynamic nature of ROSCAs where members can join and leave.

Consequently, there is a need for a model that: i) represents the impact that multiple associations of different types can have on a community and how associations can affect each other; ii) takes into account that different people in the community have different goals and therefore different behaviors within the associations; iii) takes into account the complex dynamics involved in the formation of these associations, when the entry of a new member into the association may affect another agent's decision to join or leave the ROSCA; iv) allows us to make an analysis of how different regulations in these associations may affect the community as a whole; and v) helps us understand the reasons for the prevalence of these associations around the world.

In this work, we address these gaps. We present how different associations within the same population impact individuals with different motivations. By using a network to represent how a population of agents with different motivations is distributed across different associations, we can evaluate the effectiveness of ROSCAs for saving, investing and insurance. Figure \ref{fig:image_roscas} illustrates our proposed model, which represents the distribution of 120 people across 6 existing associations, considering participant types. Our model simulates the decision-making process for joining a ROSCA according to the payoff that an agent would receive for joining an association. This reveals individuals' preferences under different conditions and how the population network evolves over time, helping elucidate why individuals prefer one ROSCA over another in different circumstances. Our model also allows us to understand how different external parameters can affect these associations and, more importantly, the community as a whole. For example, we can simulate how restrictions on ROSCA fees, on the number of participants, and on the order in which different agents are presented with the opportunity to join an association can affect the community and thus the effectiveness of these mechanisms of financial cooperation. Restrictions that would be very difficult to study without a model that represents a complete community of heterogeneous agents and multiple types of associations.

Accordingly, in this paper, we first present a methodology for understanding how an undirected network can represent the distribution of individuals with different goals across various types of associations (Section \ref{sec:Roscas_networks}). Then, we introduce a process to distribute the community of agents across different ROSCAs based on the individual preferences of the individual and the current state of the association (Section \ref{sec:Formation_process}). We demonstrate the effect that the order in which individuals join a ROSCA has on the final participation outcome. We show how policies that limit the number of participants in ROSCAs, as well as policies that limit the fees charged by the association, could harm the most financially vulnerable people in the community. We also show that our model's assumptions and results align with real-world data from surveys and empirical observations (Section \ref{sec:results}). We conclude by discussing how our model explains the global prevalence of ROSCAs and how insights from our results can inform policies to enhance ROSCA performance and improve the financial lives of the most vulnerable (Section \ref{sec:discussion}).

\section{ROSCAs as Networks}
\label{sec:Roscas_networks}

\noindent In this work, we describe how people in a community are distributed across different ROSCAs through an undirected network, as in Figure \ref{fig:image_roscas}. We use two classes of nodes, one representing the ROSCAs and the other representing the people in the community, and a link between a person and a ROSCA represents the person's membership in that association. It is useful to emphasize that, since a link represents membership, there cannot be links between nodes of the same class. This network would allow us to map the composition of ROSCAs at different points in time, improving our understanding of different types of associations with different agents and the effects of these associations in the community. Importantly, we make the assumption that once an agent joins a ROSCA, there will be consistency in his payment of the association fee and no defrauding of other members.

Although there may be different types of ROSCAs with their own characteristics, each ROSCA $m$ has two main parameters: the fee ($p_m$) that all members must pay, and the number of people in it ($n_m$). Also, there might be a maximum number of participants ($M_m$) that may be imposed by government regulations or by the participants of the ROSCA. In addition, the community is made up of individuals with different goals, motivations, and financial situations. Accordingly, we will define three types of nodes representing different kinds of individuals, as well as three types of nodes representing different ROSCAs. In summary, we introduce three types of nodes for each of the two classes (participants and ROSCAs).


\subsection*{Types of agents}

\noindent Individuals participating in a ROSCA are classified according to their objectives. Three main types have been identified in the literature: i) savers, who use the associations as a means to save money; ii) investors, who expect to use the pooled funds for investments and avoid taking out loans with interest (they could also be considered borrowers from the ROSCA perspective); and iii) vulnerable individuals to financial shocks, who use the funds to overcome unexpected financial difficulties. Therefore, they use the ROSCA as an insurance mechanism. Each type has its own characteristics and parameters. For simulation purposes, once an agent is defined as one of these types, it will remain the same type; that is, its type is fixed. To highlight their main differences, we introduce the preference vector $\mathbf{v}^m_a \in \mathbb{R}^{n_m}$. This vector defines the preference of agent $a$ for each of the possible $n_m$ turns on ROSCA $m$, as in \cite{abebe2022algorithmic}. The element of the vector at position $t$, denoted by $\mathbf{v}^m_a[t]$, defines the preference of receiving the pot in that position. We assume that a value of $\mathbf{v}^m_a[t] >0$ means that the agent would like to get the pot in position $t$, and the larger this value the stronger the preference. Equivalently, $\mathbf{v}^m_a[t] < 0$ means that the agent would not want to get the pot in this turn, and $\mathbf{v}^m_a[t] = 0$ means that the agent is indifferent.

\paragraph{Savers:} ROSCAs are often used as a mechanism to save money \cite{38_zambrano, poorEconomics}. Typically, this type of person uses the association as a way to avoid spending money and save it for future expenses \cite{8_zambrano,41_zambrano}.Therefore, as a form of improving self-discipline. This means that they do not have a clear preference for when they might receive the pot, and even in some cases some of them prefer the later turns to avoid the temptation to spend the pot if they receive it early \cite{6_zambrano}. It is also important to note that, except for the person who has the last turn, all other members of the association would receive the money sooner than if they have saved it independently. In our model, a saver $s$ has only one parameter that differentiates him from another saver, which corresponds to the amount of money available to save $d_s$. Importantly, this value is updated every time the agent joins a new association. Also, we assume that this type of person does not have a preference in the turns they receive the pot, and therefore $\mathbf{v}^m_s[t] =\mathbf{v}^m_s[t'] $ for all $ t \neq t'. $ Here, we define $\mathbf{v}^m_s[t] = \text{sgn}(d_s-p_m), $ which means that the person wants to be a member of the ROSCA $m$ only if his available amount of money is greater than its fee.

\paragraph{Investors:} Since the most common motivation for participating in a ROSCA is limited access to financial services \cite{1_zambrano}, some people use it as a way to get money to invest in a business or durable good. These people want to win the pot in the early rounds to make the investment while the opportunity is available. Accordingly, we define one parameter that defines an investor $i$, which is the time available to make an investment $t_i$, representing the individual's eagerness to obtain the pot. Therefore, the preference vector is defined as:
\begin{equation*}
    {\mathbf{v}^m_i[t]} = \begin{cases}
    1-t/t_i,&{\text{if}}\ t\leq t_i \\ 
    {0,}&{\text{otherwise.}} 
    \end{cases}
\end{equation*}
Since we assume that an investor is willing to take risks, and that the person uses a ROSCA instead of another financial mechanism due to his exclusion from the financial market, $\mathbf{v}^m_i[t]$ is never less than zero, and the preference is concentrated on the first rounds that allow him to make the investment during its availability. It is important to note that we assume investors are excluded from the financial market, not penalized. A person penalized by a financial institution might not be considered trustworthy by the association and therefore not allowed to enter the ROSCA.

\paragraph{Vulnerable:} Finally, the last type of person in a ROSCA is the one who tries to increase his resilience to future uncertain negative events by using the association as an insurance mechanism \cite{6_zambrano,8_zambrano,41_zambrano}. These individuals use the money in the pot to overcome financial or even life-threatening shocks. By winning the pot money in the early rounds, they can use it as an emergency fund that allows them to withstand possible emergencies. 

It is easy to see why winning the pot early could improve their financial situation. Imagine that a ROSCA's participant wins a pot of \$100 in the first round, if later that person faces a medical emergency that requires him to spend \$90, the person already had that amount of money thanks to the ROSCA, meaning that he could get through the emergency, and the value of the emergency would be divided by the payments to be made to the association. If the person is not in a ROSCA, the money would have to be obtained in some other way, which could be very detrimental to his financial stability or even life, if he is not able to get the amount of money needed or turns to the black market for a loan with extremely high interest. Being in a ROSCA could also be a risk for a vulnerable person. If the person does not earn the pot before the financial shock occurs, not only does the person have to take over the money associated with the emergency, but also his financial situation is weakened because of the previous money given to the association.

To capture all the factors that could affect a vulnerable person's decision to join a ROSCA, we introduce four parameters that define this type of agent $v$. We assume that the financial shocks follow a normal distribution $N(u,\sigma)$, where $u$ defines the average round of facing the adversity, and $\sigma$ the standard deviation. Depending on the time between meetings of the association, these parameters could be in terms of months, weeks or others. The expected value of these shocks is given by $S$. We also assume that the agent has a limited amount of money $d_v$ that can be spent on the association without affecting its life. Based on these parameters, we define the agent's preference by the form:
\begin{equation}
    \label{eq:preference_vulnerable}
    \mathbf{v}^m_v[t] = \frac{(((n_m-1)p_m -S)(1-Pr(x\leq t)) - (t-1)p_m)}{n_mp_m},
\end{equation}
where $Pr(x\leq t)$ is the cumulative distribution function of $N(u,\sigma)$ evaluated at $t$. The first part of Equation (\ref{eq:preference_vulnerable}) identifies how the money of the pot is used to pay for the eventual shock, which is multiplied by the probability of not receiving a shock before obtaining the pot then subtracted the amount of money given to the association before receiving the pot, finally all is divided by a factor that normalizes the equation.

\bigskip

It should be emphasized that the classification made here is not financially discriminatory. A vulnerable agent with a high average time to shock $u$ and low expected value of shock $S$, would have very similar preferences as a saver. Similarly, an investor with a long time to invest would have similar preferences as a saver. Or a saver might be in a better financial situation than an investor, but might have a lower risk aversion or no investment project. This means that the classification is primarily based on the goal a person has at the moment of joining a ROSCA, and it is this motivation that would define the behavior of the agent in the association.

\subsection*{Types of ROSCAs}

\noindent  The difference between different ROSCAs is given by the way the pot is distributed, which affects the time each person could receive it. According to \cite{Review_Zambrano}, there are three main types reported in the literature: i) Random ROSCAs, where the person who receives the pot each round is randomly selected at each meeting; ii) Fixed ROSCAs, where the order is determined at the first meeting and remains fixed in advance; and iii) Bidding or Auction ROSCAs, where the first turns are given to members who pay more. To differentiate these types of ROSCAs we introduce a vector $\mathbf{p}^m_a  \in \mathbb{R}^{n_m}$, where $\sum_{t=1}^{n_m}\mathbf{p}^m_a[t] =1$, which defines the probability that agent $a$ gets the pot on each of the possible positions of the ROSCA $m$. This probability vector depends on the type of association as well as the type of agent. It is important to note that a ROSCA does not guarantee a specific position for the agent $a$, but rather presents a range of potential options to the participant.

\paragraph{Random ROSCAs ($R$):}In this type of association, since the turns are randomly distributed, we assume that there is no possibility of swapping turns between members, so the probability is the same for all possible turns and for each type of agent, $\mathbf{p}^R_a[t] = 1/n_R$.

\paragraph{Fixed ROSCAs ($F$):}
In this type of association, since the order of the pot is determined at the beginning of the process, we assume that the agents could negotiate the turns. We assume that since the savers do not have a preference for the first turns, and since it has been seen that some individuals are willing to be more patient and take later turns \cite{18_zambrano}, they would give the first spots to the investors and the vulnerable. Since the vulnerable and the investors prefer the first rounds, they would not negotiate among themselves. 

In this way, the vector of probability for savers $s$ is defined on the form:
\begin{equation*}
    {\mathbf{p}^F_s[t]} = \begin{cases}
    0,&{\text{if}}\ t\leq n_v+n_i \\ 
    {1/n_s,}&{\text{otherwise.}} 
    \end{cases}
\end{equation*}

The probability for vulnerable and investors is given by:
\begin{equation*}
    {\mathbf{p}^F_v[t]  = \mathbf{p}^F_i[t]} = \begin{cases}
    1/(n_v+n_i),&{\text{if}}\ t\leq n_v+n_i \\ 
    {0,}&{\text{otherwise.}} 
    \end{cases}
\end{equation*}

The variables $n_v,\ n_i,\ n_s$ correspond to the number of vulnerable, investors, and savers that are in the ROSCA, respectively.

\paragraph{Bidding ROSCAs ($B$):}
Since in this type of association people could pay more to have the early rounds, we assume that the only type of person willing to do so would be the investors, the vulnerable would not have the economic resources to compete with them, and the savers would not have the motivation to fight for the first places, so the early rounds would be assigned to them. We also assume that the savers would have no problem bargaining away the next rounds to the vulnerable.

This way the probability for the investors is:
\begin{equation*}
    {\mathbf{p}^B_i[t]} = \begin{cases}
    1/n_i,&{\text{if}}\ t\leq n_i \\ 
    {0,}&{\text{otherwise.}} 
    \end{cases}
\end{equation*}
For the vulnerable:
\begin{equation*}
    {\mathbf{p}^B_v[t]} = \begin{cases}
    {1/n_v,}&{\text{if}}\ n_i < t \leq n_i+n_v \\
    {0,}&{\text{otherwise.}}
    \end{cases}
\end{equation*}
Finally, for the savers:

\begin{equation*}
    {\mathbf{p}^B_s[t]} = \begin{cases}
    0,&{\text{if}}\ t\leq n_v+n_i \\ 
    {1/n_s,}&{\text{otherwise.}} 
    \end{cases}
\end{equation*}

 Having defined how a network can capture the distribution of a community across different financial cooperation mechanisms, we can use tools to analyze these communities. Our focus is now on understanding the process that distributes a population of agents across ROSCAs and how the formation process affects the final structure of the network.

\section{Conformation of Associations}
\label{sec:Formation_process}

 Our goal is to simulate a scenario where each community member decides whether or not to join a ROSCA. To do so, we define a payoff value when an agent is given the opportunity to join or leave an association. This value depends on the preferences of the agents as well as on the current participants of the ROSCA. Each node (represented by $j$) decides whether to form links based on a payoff function (denoted by $u_j(g)$), which depends on the current network (represented by $g$).

When forming the network, an agent and a ROSCA are chosen using a specific mechanism, and the payoff received by a possible link is calculated for each of them; if there is no link between them and both have a positive payoff, the link is created; if the link exist but the agent receives a negative payoff due to changes in the composition of the association, the link is removed. The order in which each node is selected to evaluate links, the formation process, which represents the order in which different people are presented with the opportunity to evaluate an association, would affect the final product. This is because the decision of one agent would influence the network and the choices of other agents. Therefore, the role of the formation process is critical to the final outcome. The resulting network can be analyzed to understand how the formation process shapes its structure, and the insights gained would provide valuable information about the role of ROSCAs in society. 

 It is important to note that the process defined below tries to capture the particularities and is defined specifically for a complex scenario of a community with multiple informal financial associations. Therefore, even tough it can be classified as a strategic network formation process, this work does not intend to provide a comprehensive analysis on this topic. For a detailed examination of strategic network formation techniques, refer to \cite{strategic_1, strategic_2, strategic_3} 

\subsection*{Definition of the fitness}

\noindent The fitness obtained by a node in a network is defined in this model as the sum of the payoffs supplied by each link individually. Hence $u_j(g) = \sum_{m \in N_j} f(j,m)$, where $N_j$ is the set of neighbors of $j$. Since in our case we only have links between people and ROSCAs, there is no need to define a payoff for a relationship between agents of the same class. We should only define the payoff that an agent would get by being in a ROSCA, and the payoff that an association would get by having an extra person in it.
    
The payoff a person would have from being in a ROSCA is determined by his individual preferences and the probability of turns the association provides; a person wants to be in an association that allows him to achieve his goals. Therefore, we define the fitness that a person $a$ receives from being in a ROSCA $m$ as the dot product of the agent's preference vector and the ROSCA's probability vector, i.e., $f(a,m) = (\mathbf{v}^m_a)^T \mathbf{p}^m_a$. As we can see, the larger this value, the greater the coincidence between ROSCA and the agent's preferences, while if this value is smaller than zero, there are more chances that the agent will get a turn that does not benefit him. Thus, if $f(a,m) \geq 0$ the agent would benefit from being a part of the association.

In our model, the payoff of a ROSCA is tied only to the existence of a bound on the number of members. If there is no bound, we assume that the association would accept anyone who wants to join it. Therefore, the decision to form a connection rests solely with the agents. However, if $M_m$ is defined, a ROSCA would accept everyone until $n_m=M_m$, and would only accept someone if a current participant decides to leave the association. 

\subsection*{Allowance for various links}
There are some additional considerations that we should take into account, such as the existence of different links, which means that a person could be in several ROSCAs at the same time. To extend the capacity of a person to join various ROSCAs, in addition to the fitness defined previously, we add some considerations in the process of a person adding so many links. These considerations changes according to the type of agent, expecting to represent their initial goals, and that the process is adjusted to their interest.

\paragraph{Savers:}
Since the goal of this type of person is to save the highest amount of money, they would be in a lot of ROSCAs as long as $d_s \geq 0$, i.e., they save as much as they can by making $d_s$ as small as possible. An example of this kind of behavior is presented in \cite{poorEconomics}, where the case of a woman who belonged to 5 ROSCAs is shown. Therefore, when the opportunity to join an association appears and the agent wants to join it based on fitness, the value of $d_s$ should be updated so that the factor of that ROSCA is taken into account for future decisions. Since the associations are also used as a mechanism to build communities, where the creation of social capital is sometimes more important than the economic benefit it would generate \cite{Review_Zambrano}, we assume that once a saver enters a ROSCA, the person would stay in it because of the invisible effect of the community and the established relationships with its members.

\paragraph{Investors:}
Since this type of person wants to use the money for a concrete investment, and the pot of one ROSCA is sufficient for this purpose, an investor has no interest in being in multiple associations because we assume that no agent would deceive the association. The investor would be assured of receiving the desired money. An investor would only change ROSCAs looking to be in the one that is better for him, so if the agent evaluates the ROSCA $r$ and $f(i,r)> f(i,m)$, where $m$ is the association he is actually in, the investor joins $r$ and leaves $m$.

\paragraph{Vulnerable:}
Since we assume that this particular individual wishes to use the funds from the collective pool to withstand unforeseen circumstances, he should and would participate in several favorable ROSCAs to increase the likelihood of receiving the funds before a disruptive event \cite{zambrano2022variations}, as long as his available funds $d_v$ allow him to cover the associated fee. Thus, similar to savers, when the opportunity to participate in a ROSCA arises and the individual intends to join based on suitability, the value of $d_v$ must be adjusted. Furthermore, as long as this value remains positive, the individual would participate in ROSCAs that yield a positive suitability. In the event that the individual evaluates a ROSCA $r$ and determines a positive suitability, but the fee exceeds the remaining $d_v$, the agent would compare this association with the ones he actually belongs to. If one of these ROSCAs gives a lower payoff than the one the agent is evaluating, and if leaving that association would give the agent the money needed to join the new association, then the agent joins the new association and leaves the old one.

\subsection*{Stability of the resulting network}
In our model, at each execution, an agent and a ROSCA are selected to evaluate whether to make or break a connection, simulating the complex dynamic nature of the environment. It is easy to see that the process has an initial state, but should also have a resting state. The resting state of this process could be one in which there are no changes in the composition of the associations. Or it could be a state that emerges after a the maximum number of executions is reached. This final state is the one that helps us study the effects of different constraints and the one that reveals the consequences of the existence of different associations in a heterogeneous community. Consequently, to determine the convergence of the process and the characteristics of the resulting network, the concepts of pairwise and Nash stability can be used. These concepts guarantee that the resting state obeys certain conditions and that the final outcome of the process is not only a consequence of the randomness at the moment of choosing the agent and ROSCA at each iteration.

 A network is pairwise stable if no agent benefits from severing a link,
 $$\sum_{m \in N_a} f(a,m) \geq \sum_{m \in N_a} f(a,m) - f(a,j),\ \forall j \in N_a,$$
 meaning that the relationships must be beneficial, and no two agents both gain from adding a link. And also,
 $$\sum_{m \in N_a} f(a,m) + f(a,j) > \sum_{m \in N_a} f(a,m)$$
 implies $$ \sum_{k \in N_j} f(j,k) + f(a,j) <\sum_{k \in N_j} f(j,k),\ \forall a \notin N_j, \wedge, j \notin N_a ,$$
 meaning that beneficial relationships must be pursued when available. 
 
 On the other hand, the concept of Nash stability represents that no player wants to delete any set of its links, 
 $$\sum_{m \in N_a} f(a,m) \geq \sum_{m \in N_a} f(a,m) - \sum_{k \in S_a} f(a,k),\ \forall S_a \subset N_a .$$

In our particular scenario, given the definition of the fitness, it can be ensured that when the final network is pairwise stable, it is also Nash stable, thereby rendering it pairwise Nash stable. Consequently, since the resting points of the formation process must be pairwise stable, they are also Nash stable.

\begin{theorem}
    All pairwise stable networks are Nash stable.
\end{theorem}

\begin{proof}
    The network is pairwise stable if $f(a,j) \geq 0,\text{ for all } j \in N_a$. 
    
    If the network is Nash stable, then  $\sum_{k \in S_a}f(a,k)  \geq 0,\text{ for all } S_a \subset N_a$.
    
    Therefore, if the network is pairwise stable, $ f(a,j) \geq 0,\ \text{ for all } j \in N_a$. Hence, $ \sum_{k \in S_a}f(a,k)  \geq 0,\ \text{ for all } S_a \subset N_a$ making it Nash stable too. 
\end{proof}

Nevertheless, it would be very difficult to calculate the specific resting point that the process would generate because of all the factors needed to take into account, and the particularities of each case (e.g., the quantity and types of ROSCAs, the quantity of agents, the parameters of these agents, the order of decision of them, among others). Nevertheless, we can obtain some characteristics that these resting points would have: i) first of all, since the decision to join a ROSCA depends only on their money available, savers would belong to the associations that are first presented to them. This is similar to a person who is introduced to a ROSCA by a friend and therefore stays in it because of the social connections that person has in that group. It is important to see that the distribution of savers directly affects the number of people in each ROSCA, and the value of the pot, therefore the probability vector of the investors and the vulnerable to get the pot in the association, affecting the choices of these two types of agents and determining the final outcome of the formation process; ii) unless every association is on its full capacity according to $M_m$, we would expect that all the investors and savers are participants of a ROSCA, due to the non-negativity of their preference vector; and iii) since in the fixed ROSCAs there is no difference in the probability vector for vulnerable and investors, we would expect that if a bidding ROSCA and a fixed ROSCA have the same number of savers, the number of investors in the bidding ROSCA would be the same as the number of investors plus vulnerable in the fixed ROSCA, providing a direct relationship between fixed and bidding ROSCAs.

\section{Results}
\label{sec:results}

\noindent In this work, we have conducted several simulations that help us to evaluate different aspects of ROSCAs. First, we study the effect of possible regulations imposed in these associations, such as limiting the number of people in them or possible restrictions on the fee. Although ROSCAs are an informal mechanism for financial cooperation, they are limited by the laws of the country in which they are located. For example, in Colombia, the formation of ROSCAs with more than 20 members is considered illegal. It is in this context that we want to understand the implications and consequences of these kind of policies and their effects. Then, we analyze how the order in which different people are presented with the opportunity to join a ROSCA would affect the final number of vulnerable people who could benefit from these associations. Finally, we evaluate our model and the results obtained using empirical data. All this information could allow us to get a better understanding of these mechanisms of financial cooperation, as well as to generate policies that could improve the performance of these associations.



Since our main interest is in the use of ROSCAs as a mechanism to improve the financial situation of people from low-income communities, in order to analyze the results obtained, we would take into account the number of vulnerable people (insurance seeker) who are in an association at the resting point of the process. The higher this number, the more people are positively affected by the existence of ROSCAs and could improve their financial situation. Also, as described before, since we expect that all savers and investors would be in an association, depending on the maximum number of participants $M_m$, we already know how they would benefit from these mechanisms of financial cooperation. Therefore, we do not use as a measure the amount of these types of agents, even though their distribution would be crucial for the final distribution of the vulnerable.

\subsection*{Effects of limiting the fee of a ROSCA}
 An important policy that could be applied to a ROSCA is related to a maximum fee $p_m$ that could be charged by the association. In some cases, there is a limit to the amount of money that can be collected by a person. For example, in Colombia a person cannot receive from a community an amount of money higher than 50\% of the value of his assets. Therefore, assuming a ROSCA has a treasurer who collects money from the association at each round, that treasurer should meet this requirement, indirectly limiting the fee of the ROSCA.

 To study the effects of this regulation, we should take into account two factors that could affect a vulnerable: the available money $d_v$ and the preference vector. It is clear to see that the lower the fee of the ROSCA, the higher the quantity of vulnerable people that could consider joining an association, because it would affect less their financial stability. 
 
 Related to the preference vector for the vulnerable people, we can simplify its calculation in Equation (\ref{eq:preference_vulnerable}), as:

 \begin{equation*}
     \mathbf{v}^m_v[t] = \left(  \frac{n_m-1}{n_m} - \frac{S}{n_mp_m} \right)(1-Pr(x\leq t)) - \frac{t-1}{n_m}.
 \end{equation*}
 
As we can see, the effect of the fee is related to the difference between the size of the pot and the size of the expected shock (the value of the financial emergency faced by the agent), the higher this value, the higher it must be the money obtained on the association. Therefore, if the fee is limited, the only way to increase the size of the pot is to increase the number of people in the association. In summary, if the fee is limited, more vulnerable would be able to consider joining an association, but the more participants the ROSCA should have in order to actually join it, going against a regulation that limits the number of participants allowed. 

The optimal fee should be low enough for the vulnerable to consider paying the fee, but high enough to grow the pot without the need for many participants in a ROSCA, so each association should set its fee according to the specific needs of its actual members. A common policy affecting the fee in several associations, without taking into account the different characteristics of them, could be very harmful for the vulnerable.

\subsection*{Effects of limiting the amount of participants}

\begin{figure*}[!t]
    \centering
    \includegraphics[width =1 \textwidth ]{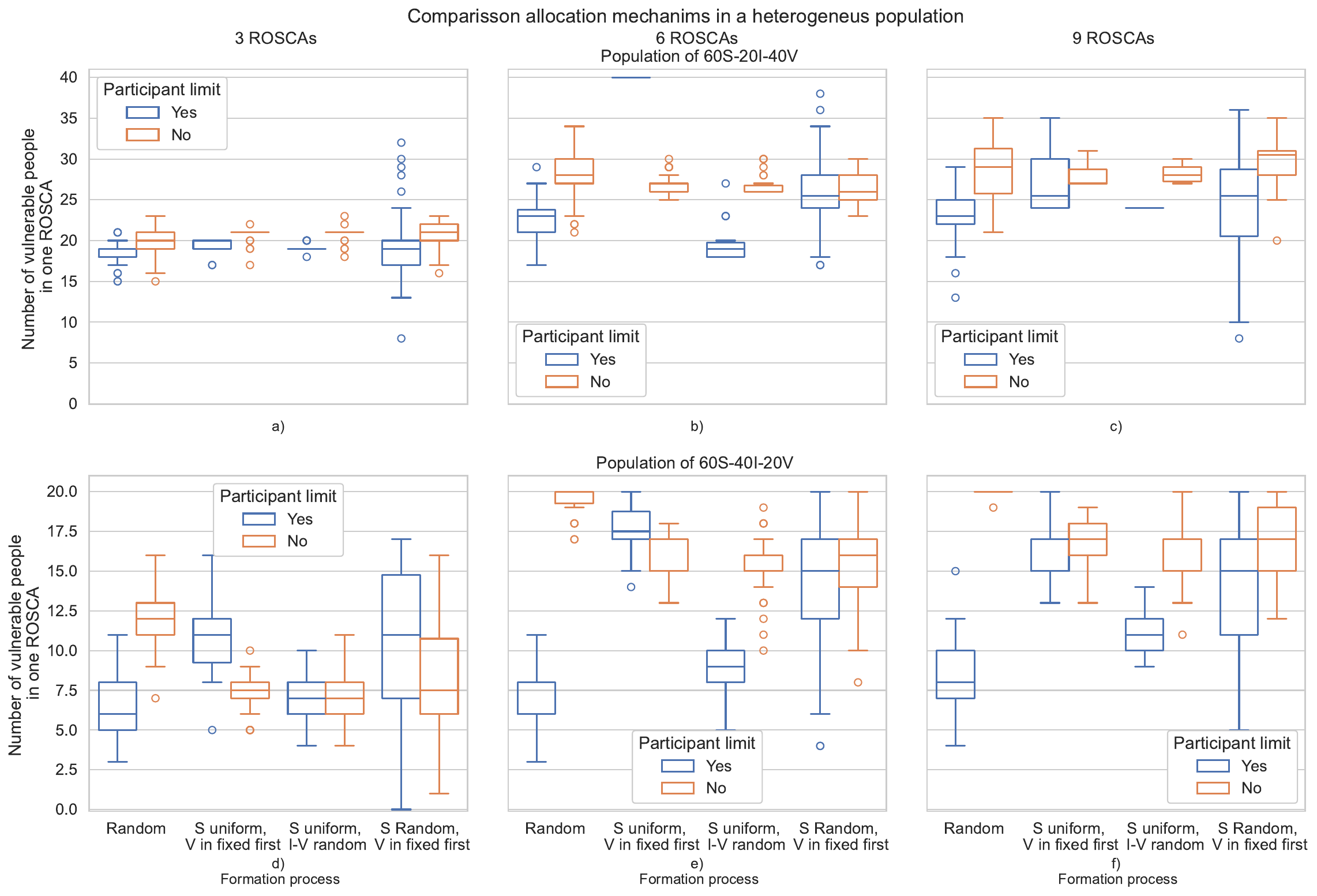}
    \caption{
    Results showing the number of vulnerable people in a population of 120 agents in different communities that could belong to a ROSCA according to different allocation mechanisms and in associations with and without limits. Figures a)-c) show the results for a population divided into 60 savers, 20 investors and 40 vulnerable people. Figures d)-f) are for a population of 60 savers, 40 investors and 20 vulnerable people. In figures a) and d) there are 3 available associations, one of each type. In figures b) and e) there are 6 ROSCAs, two of each type, while in figures c) and f) there are 9 ROSCAs, three of each type. The vulnerable agents have a random value of $u$ between 5 and 10 and an average value of shock $S = 700$. Also the value of $d_v$ and $d_s$ allows a vulnerable and a saver to be in only one association. For each case, 50 different executions were run. The limit of participants is 120 divided by the number of ROSCAs.}
    \label{fig:results_1}
\end{figure*}

Figure~\ref{fig:results_1} shows the number of vulnerable agents participating in a ROSCA after the formation process, under different allocation mechanisms. These mechanisms define the order in which potential connections are evaluated (a concept we will explain later), and are compared for ROSCAs with and without participant limits.

The results indicate that, in most cases it does not matter what allocation mechanism is used, the associations that do not have a limit on the number of participants allow a greater number of vulnerable people to join them. This can be attributed to their ability to reach their full potential. For instance, consider a fixed ROSCA limited to 20 members—if a vulnerable person wishes to join, they may be excluded due to regulatory constraints, even when participation would be beneficial for them

Another important aspect of the ordinance is the creation of new ROSCAs. As we can see, the more ROSCAs in a society, the better for the weaker members of the community. In Figure \ref{fig:results_1} we can see that in the cases of 3 ROSCAs with a limit of 40 participants each, the quantity of vulnerable people in the community getting a positive impact is lower, no matter what allocation mechanism is used or the distribution of the population, than the same community with 6 ROSCAs. Nevertheless, this effect is gradually reduced, there is no significant difference between 6 ROSCAs and 9 ROSCAs. This means that the initial impact of limiting the number of participants could be at least partially reduced by creating new ROSCAs in the community, but to a point where more ROSCAs do not translate into better opportunities for vulnerable people. 

It is important to acknowledge, however, that empirical studies have documented a decline in trust and perceived cohesion as the size of an association increases. Larger groups tend to exhibit weaker social bonds and a diminished sense of community, which can reduce the effectiveness of collective financial arrangements. Notably, research suggests that the upper limit for maintaining group cohesion over time is approximately 150 individuals \cite{dunbar1,dunbar2}. If this threshold is exceeded, some members may fail to fulfill their ROSCA obligations. Our simulations, however, are based on communities of 120 individuals, remaining within this theoretical limit and thereby preserving the validity of our results.

\subsection*{Effect of different formation processes}


\noindent As mentioned before, the order in which agents are presented with the opportunity to join a ROSCA affects the final network. Therefore, the allocation mechanism used affects how many agents could benefit from the associations. We want to compare different allocation mechanisms to find common features that give the most vulnerable in the community a chance to survive and allow each type of person to enjoy the benefits of these associations.

In designing the different allocation mechanisms, we consider how each type of ROSCA affects the most vulnerable in the community. It is easy to see that if there are no investors, fixed and bidding ROSCAs are equally beneficial to the vulnerable, but if there are some, the fixed ROSCAs are better because they still allow the vulnerable to access the first rounds. On the other hand, to evaluate how random ROSCAs affect the community and the vulnerable people in it, we can calculate under what circumstances it is convenient for this type of person to join this type of association. Consequently, we determine the conditions under which $f(v,R) \geq 0$, in accordance with the preference vector of a vulnerable individual and the probability vector of a random ROSCA. By developing the expression $(\mathbf{v}^R_v)^T \mathbf{p}^R_v = f(v,R) \geq 0$, and assuming that $S < (n_R-1)p_R$, we obtain: 
\begin{equation*}
    \begin{split}
        \sum_t Pr(x\leq t) & \leq n \left(  1- \frac{1}{2\left( 1-\frac{S}{(n-1)p_0} \right) } \right).
    \end{split}
\end{equation*}

If we analyze this expression according to the values that $S$ could take related with the amount of money that could earn with the ROSCA, we obtain:
\begin{equation*}
    {\sum_t Pr(x\leq t) } \leq \begin{cases}
    n_R/2 ,&{\text{ if}}\ S = 0 \\ 
    {0}&{\text{ if}}\ S = (n_R-1)p_R/2.
    \end{cases}
\end{equation*}

Since the expected value of the money given to the association before receiving the pot is $(n_R-1)p_R/2$ (due to the equal probability of the different rounds) an agent should only join a random ROSCA if the value of the shock is less than this, otherwise its financial stability would be in danger. 

An analysis of the results shows that an agent would need an expected time of the shock, $u$, to exceed $n_R/2$, as well as a relatively low value of the expected shock, in order to join a random ROSCA. This means that a very vulnerable person would not be able to join a random ROSCA, and only those who are close to being savers would benefit from it. So, if a very vulnerable person is given the opportunity to join one of these types of associations, he would not join it, but by doing the process of evaluating it, the agent loses the opportunity to evaluate a more beneficial ROSCA, and another vulnerable person or investor could take a place in that more beneficial association. 

Based on the previous information, we compare four different allocation mechanism. The first consists in presenting a random selected agent with the opportunity to join a ROSCA selected by chance, this will be useful as a baseline to measure the potential of the associations in the community. The second allocation process consists in equally distributing the savers on the population among all the ROSCAs and then giving priority to the vulnerable to be the first to be presented with the opportunity to be in a fixed ROSCA. In the third process, the savers are also uniformly distributed, but the vulnerable and the investors are randomly selected and given the opportunity to join a randomly selected ROSCA. Finally, the last process randomly distributes the savers among the available associations, but continues to give the vulnerable the opportunity to be the first to be presented with the opportunity to be in a fixed ROSCA.

As we can see in Figure \ref{fig:results_1}, despite the different allocation mechanisms, when the ROSCAs are not imposed with a limit of participants, the amount of vulnerable people in one of these mechanisms of financial cooperation does not present a significant change according to different allocation mechanisms. This is due to the fact that in the absence of a limit, the ROSCAs would converge to their optimal allocation and therefore the order in which the agents are presented with the opportunity to join different ROSCAS does not make a significant impact. 

Alternatively, if there is a clear limit to the number of people in an association, the allocation mechanism will affect the number of vulnerable people who get a place in one of them, depending on the size of that limit. In a community with only 3 ROSCAs and with many vulnerable people (Fig. \ref{fig:results_1}.a)), the different allocation mechanisms do not show significant differences. In all cases, almost half of all vulnerable people belong to an association, which is explained by the fact that the number of people in each mechanism is so high that the first turns that would be useful for the vulnerable people would be taken by other vulnerable people or investors in the community. When the same population has 6 or 9 ROSCAs available (Figs. \ref{fig:results_1}.b)-c)), the effect of the allocation mechanism is clearly defined. We can observe that when the vulnerable in the community are initially presented with the chance to join a fixed ROSCA, the average amount of them that could benefit from these associations increases, regardless of the mechanism in which the savers were distributed. 

The effects of the different allocation mechanisms are more pronounced in populations with a reduced amount of vulnerable compared to savers, as shown in Figures \ref{fig:results_1}.d)-f). In these cases, we can see how only allowing the vulnerable to be the first to join a fixed ROSCA significantly increases the amount of vulnerable in an association, especially in populations with a high amount of ROSCAs. This explains why, in a community composed mostly of vulnerable people, ROSCAs would not be an efficient mechanism of financial cooperation, and why, if they are created, these associations do not have a good chance of surviving in the long run. We can also understand why many associations are composed of people with similar socio-economic backgrounds, and also why the proportion of middle-income individuals in ROSCAs is higher than that of low-income individuals \cite{56_zambrano}. 

Another important fact is that a random or uniform distribution of savers in most cases does not affect the expected number of vulnerable people in a ROSCA, although a uniform distribution reduces the variance of the results. This implies that whether the form in which the savers are distributed affects the potential of these associations, in practice the ROSCAs are not greatly affected by how the savers are distributed among the available ROSCAs, while not all of them are concentrated in the same association. This result, in conjunction with the previous one, provides a straightforward insight. By allowing a vulnerable individual the initial option to evaluate a fixed ROSCA, it is possible to enhance the utility of these mechanisms of financial cooperation as a means of improving the lives of the most vulnerable people in a community, particularly in communities where the majority of the population are savers.

\subsection*{Evaluation with real data}
To evaluate our model and compare our results, we utilized data from a survey conducted in Colombia examining participants' involvement in ROSCAs alongside other socio-economic factors. We analyzed interviews with 50 individuals from different communities who were asked about their motivations for joining associations, the benefits of membership, their roles, the types of ROSCAs they participated in, and other characteristics of their associations. The data collection procedures for this study were reviewed by the Ethics Committee of the Universidad de Ibagué, Colombia, which determined that the research involved risk-free procedures. Ethical approval was granted under Project Code 9-527-ESP (Ethics Committee Document No. 22, August 22, 2022). This empirical data enabled us to validate our findings and assumptions against real-world community experiences.

Among the 50 participants, we found that 33 could be classified as savers (whose primary purpose is saving money), 9 as vulnerable, and 8 as investors. This distribution yields approximately 66\% savers, 18\% vulnerable, and 16\% investors, which aligns with our theoretical results suggesting that communities should comprise a high proportion of savers for ROSCAs to be effective.

Our analysis confirmed that the assumptions underlying our preference vector generation for each agent type were consistent with observed behaviors. For instance, one participant sought to use ROSCA funds for university tuition and required early access due to institutional deadlines, a clear manifestation of an investor's temporal parameter $t_i$. Vulnerable individuals similarly preferred early positions to access funds for overcoming financial difficulties or paying existing loans, thereby avoiding additional interest charges. Conversely, savers sometimes favored later rounds, as one ROSCA organizer explained: some participants avoid early rounds because they prefer not to receive the pot immediately while continuing to make contributions. We also observed that once savers join a ROSCA, they rarely switch associations unless major events occur, as they develop trust and close relationships with other members.

The survey revealed that despite legal regulations, some individuals participated in ROSCAs exceeding 20 members. One association included 50 participants. Initially intriguing, our model results explain this phenomenon. As demonstrated, removing participant limits allows ROSCAs to reach their full potential and benefit more community members. Vulnerable individuals and investors may be attracted to larger associations for bigger early-round payouts, while savers can accumulate larger amounts.

Another significant finding from the interviews was that some ROSCAs impose intrinsic participant limits, not through government regulations but by the participants themselves. This suggests that our analysis of membership limitations could be extrapolated to countries or regions without legal restrictions on this factor.

Survey data showed that only 3 participants were in random ROSCAs, while the remainder were in fixed ROSCAs. This distribution validated our assumptions about association probability vectors. Participants in fixed ROSCAs frequently described instances where turns were redistributed to help members in urgent need, while those in random ROSCAs never reported such experiences. This finding supports our conclusion that vulnerable individuals should prefer fixed ROSCAs to achieve their goals, as random ROSCAs would not accommodate their needs.

These empirical findings provide valuable validation for our model assumptions. While our sample from Colombia offers meaningful insights into ROSCA behavior, expanding this analysis to include participants from diverse regions and larger samples of random ROSCAs could further strengthen the robustness of these results.

\section{Discussion}
\label{sec:discussion}

This study makes a significant contribution to the theoretical understanding of ROSCAs in complex scenarios with multiple agents with different goals and motivations, and with multiple associations coexisting in a community. The novel methodology developed allows us to study the dynamics of these scenarios and gain insights that were not previously possible. Our approach addresses several questions that have remained unanswered in the existing literature on ROSCAs, including the reasons that motivate an individual to choose one association over another and the impact of diverse associations on a community as a whole. It is also noteworthy that the model incorporates many observations obtained from empirical data, including the survey conducted in Colombia, as well as various aspects previously reported in the literature. This evidence demonstrates the model's ability to accurately describe real-world circumstances. Moreover, the findings could be used to suggest policies that could improve the effectiveness of these associations, especially in helping the most vulnerable, and to explain the prevalence of ROSCAs worldwide. 

\subsection*{Prevalence of ROSCAs}

\noindent The prevalence of ROSCAs in practice cannot be explained by analyzing each association in isolation. The combination of different types of ROSCAs in a community of agents with heterogeneous objectives is what explains the use of these financial mechanisms worldwide. Each of these types of financial mechanisms complement each other and allow different types of people to benefit from them. 

\subsubsection*{Impact of different agents}
As we have explained earlier, each type of agent is motivated by its own goals and objectives, but in search of them, they end up helping each other through these mechanisms of financial cooperation. The savers, while seeking to save money, help the investors to get the money needed for an investment, and the vulnerable to improve their resilience against uncertainties and threats. Investors, while seeking to improve their financial lives through investment, help savers achieve their goals and, in some cases, help the vulnerable obtain a larger pot. Finally, even though the vulnerable are the people in the most difficult economic situation, they end up helping the savers and investors to get more money at the end of the process, increasing the size of the pot, all while pursuing their own goals. All this without taking into account the invisible effects of these associations as mechanisms to meet people who can improve a person's career or present opportunities for future business, a reality reported in literature \cite{91_zambrano}. Therefore, this is another example of how altruistic behavior that improves the welfare of a community can arise as a direct consequence of the selfish motivation of rational agents, a phenomenon \cite{nowak2011supercooperators} showed in different scenarios.

\subsubsection*{Impact of different ROSCAs}
Each type of ROSCA plays an important role in the community. They have different benefits for different types of people, and they complement each other so that the community as a whole can benefit.

To understand the importance of random ROSCAs, we need to take into account that even though a high amount of savers in fixed and bidding ROSCAs is fundamental for investors and vulnerable to reach their goals, if a community has many savers, they could occupy spots that could be useful for other members of the population, especially in situations when there is a limit on the number of participants. Here, random ROSCAs play an important role. They allow savers who want to be in various associations to choose one of them, leaving space on the other associations to the other groups of people who need it most, or that savers that are currently looking to join an association do not fight with investors or vulnerable for a place in a bidding or fixed ROSCA.

On the other hand, fixed ROSCAs are the most convenient for the most vulnerable people in the community because they allow them to negotiate the first rounds with the savers on them, competing on an equal footing with the investors. However, if a community had only this type of ROSCA, all investors would join them, leaving the most financially vulnerable people unable to enjoy the benefits of the associations.

Bidding ROSCAs are better for investors because they have guaranteed access to the first shifts. If a community only has this type of association, the most affected would be the vulnerable in the community because they would not have the money to compete for the first turns. Therefore, when a community has bidding and fixed ROSCAs, it allows the investors to take advantage of the bidding ROSCAs, leaving away the fixed ROSCAs, allowing more vulnerable people to take advantage of them, benefiting the community as a whole.

\subsection*{Possible policies}  
\noindent Based on the results presented, we can think of some possible policies that could easily improve the performance of these mechanisms of financial cooperation. The first one could be implemented at the moment of the creation of a new association. It is important to note that although in the process of creating new ROSCAs, the definition of its type depends on the initial agents who create it, so it is based on the type of these agents, there could be made some policies to incentivize the creation of the ROSCA that could be more beneficial to the community as a whole. For example, if there are some vulnerable people in the community, even if some of the savers want to create a random one, they could be encouraged to create a fixed one instead, which would benefit the vulnerable.

Another policy might simply be to ensure that the most vulnerable people in a community are the first to be offered the opportunity to belong to a fixed ROSCA once it is established, or that when a vulnerable person is looking for a ROSCA, they are first presented with the fixed ROSCAs that exist in the community. 

 As shown in \cite{abebe2020subsidy}, in order to effectively allocate resources as subsidies to vulnerable people, income shocks that might occur should be taken into account, although this information is very difficult to obtain and measure. However, as we have shown, ROSCAs incorporate this principle because the distinction between different types of agents is made independently of their resources, but rather of their goals, and the goals of a vulnerable person are based on his knowledge of his propensity to shocks. Therefore, government institutions could explore policies that encourage the creation of ROSCAs or the use of these associations to transfer and manage subsidy funds.

\section*{Conclusion and Future Directions}
\label{sec:conclusion}

\noindent This article presents a new model for studying the influence of ROSCAs as mechanisms of financial cooperation. The approach provides a comprehensive view of the environment in which multiple agents with different goals and objectives decide to join an association based on their own interests. The model is based on the process by which an individual joins an association.

It is shown that policies limiting the number of people in an association could harm the most vulnerable members of the community. However, if these policies are accompanied by the creation of new associations, the negative effects could be mitigated. Additionally, simple policies that prioritize the vulnerable in joining associations that benefit them can enhance the impact of these financial cooperation mechanisms. The assumptions and results of this model align with those found in a survey conducted in Colombia, validating its ability to describe real scenarios and serve as a tool for studying and improving financial cooperation mechanisms.

In addition, we explain how this model helps to elucidate the prevalence of ROSCAs around the world, as a result of altruistic behavior arising from rational agents seeking to achieve their own goals. We also discuss how the results can be used to design policies that improve the performance of ROSCAs as mechanisms for improving the lives of the most vulnerable.

Future research should concentrate on examining the impact of community networks on the formation of ROSCAs. It is assumed that every individual in the community has the opportunity to join any association. However, empirical evidence indicates that established ROSCAs typically only accept new members if they are recommended by current members. Additionally, our model assumes that once an agent joins a ROSCA, he will consistently pay the association fee and refrain from defrauding other members, despite documented cases of fraud. Incorporating these possible situations could be an interesting future direction.

\section*{Acknowledgments}
This work received partial support from Universidad de los Andes, Universidad de Ibagué and from Google through the Google Research Scholar Award. 


%
%
%





\end{document}